\documentclass[11pt,twocolumn,a4paper]{article}
\usepackage[T1]{fontenc}
\usepackage[utf8]{inputenc}
\usepackage[top=15mm,bottom=15mm,left=17mm,right=17mm,columnsep=7mm]{geometry}
\usepackage{mathptmx,microtype,amsmath,amssymb,amsthm,float,enumitem,booktabs,tabularx}
\usepackage{tikz}
\usepackage[nospread]{flushend}
\usepackage[colorlinks=true,linkcolor=black,citecolor=black,urlcolor=blue]{hyperref}
\usepackage{orcidlink}
\hypersetup{pdftitle={Recognizing Completely Reachable Automata in Linear Time},pdfsubject={Optimal linear-time recognition of complete reachability}}
\newtheorem{theorem}{Theorem}[section]
\newtheorem{lemma}[theorem]{Lemma}
\newtheorem{corollary}[theorem]{Corollary}
\newcommand{\W}{\mathcal W}
\newcommand{\V}{\mathcal V}
\newcommand{\rank}{\operatorname{rank}}
\newcommand{\SCC}{\operatorname{SCC}}
\newcommand{\Sink}{\operatorname{Sink}}
\newcommand{\proc}[1]{\textup{\textsc{#1}}}
\newcommand{\kw}[1]{\textbf{#1}}
\newcommand{\id}[1]{\mathsf{#1}}
\newcounter{linecode}
\newcommand{\pc}[2][0]{\par\stepcounter{linecode}\noindent\hangindent=\dimexpr2.2em+#1em\relax\hangafter=1\makebox[1.65em][r]{\scriptsize\arabic{linecode}}\hspace{.55em}\hspace*{#1em}#2\par}
\floatstyle{ruled}\newfloat{algorithm}{tbp}{loa}\floatname{algorithm}{Algorithm}
\newcommand{\panel}{\footnotesize\raggedright\setlength{\parindent}{0pt}\setlength{\parskip}{0pt}\setlength{\baselineskip}{10.2pt}}
\setlist[enumerate]{leftmargin=*,itemsep=3pt,topsep=4pt}

\title{Recognizing Completely Reachable Automata in Linear Time}

\author{
    John W. Nicol \orcidlink{0009-0000-4060-7307}\\
    \small jnicol1994@alumni.cmu.edu
}

\date{}

\hypersetup{pdfauthor={John W. Nicol}}
\begin{document}

\makeatletter
\twocolumn[{\begin{center}
{\LARGE\bfseries \@title}\par\vspace{7pt}
{\normalsize\begin{tabular}{c}\@author\end{tabular}}\par
\end{center}
\begin{list}{}{\setlength{\leftmargin}{9mm}\setlength{\rightmargin}{9mm}}
\item[]\small\textbf{Abstract.}
An automaton is completely reachable if every nonempty subset of its states is the image of the whole state set under some input word. For a complete deterministic automaton with $n\ge2$ states and $\sigma\ge2$ letters, we improve the $O(\sigma n^2)$ bound of Ferens and Szyku\l a to optimal worst-case time $\Theta(\sigma n)$, retaining their representation of all nonempty unreachable subsets of maximum cardinality through pairwise disjoint complements. For binary automata, the resulting $\Theta(n)$ bound improves the $O(n\log\log n)$ bound of Casas and Volkov. Our implementation uses $\Theta(\sigma n)$ words of working space in the worst case. The main results are verified in Lean~4.
\end{list}\vspace{4pt}}]
\makeatother

\section{Introduction}
A deterministic finite automaton is \emph{completely reachable} if every nonempty subset of its states is the image of the whole state set under some input word. This strengthens synchronization, which requires such a word only for a singleton. The recognition problem asks whether a given automaton has this property, without listing its exponentially many subsets.

For an automaton with $n$ states and $\sigma$ letters, Ferens and Szyku\l a~\cite[Theorem~4.7 and Remark~4.8]{FS} gave an $O(\sigma n^2)$ recognition algorithm that can also represent all nonempty unreachable subsets of maximum cardinality by their pairwise disjoint complements. Casas and Volkov~\cite{CV} obtained an $O(n\log\log n)$ recognition algorithm for binary automata. We reduce these bounds to $\Theta(\sigma n)$ and $\Theta(n)$, respectively, while retaining the same rejection output, and prove a matching transition-query lower bound.

\begin{theorem}\label{thm:main}
For $n,\sigma\ge2$, the optimal worst-case time for recognizing complete reachability is $\Theta(\sigma n)$. An algorithm meeting the upper bound uses $\Theta(\sigma n)$ working space in the worst case. On rejection, it represents all nonempty unreachable subsets of maximum cardinality by their pairwise disjoint complements, with at most $n$ states in total.
\end{theorem}

\begin{proof}
Lemma~\ref{lem:orbit} and Theorem~\ref{thm:implementation-correct}
give correctness. Theorem~\ref{thm:upper} gives the time, working-space,
and output bounds; Theorem~\ref{thm:lower} gives the matching time
lower bound.
\end{proof}

Section~\ref{sec:outline} outlines the algorithm, and Section~\ref{sec:scheme} justifies it.
Section~\ref{sec:implementation} describes the implementation,
and Section~\ref{sec:correctness} proves its correctness.
Section~\ref{sec:complexity} analyzes its complexity,
and Section~\ref{sec:optimality} proves optimality.

\section{Related work}\label{sec:related}
Bondar and Volkov~\cite{BV} began the systematic study of complete reachability. Ferens and Szyku\l a~\cite{FS} obtained their quadratic recognition algorithm from a witness criterion and a reduction graph. Its edges record implications restricting unreachable sets of maximum cardinality. We retain this witness framework and the update of the reduction forest in their Section~4.4, while generating candidates incrementally and representing permutation images implicitly.

The proof of Hoffmann's orbit criterion~\cite[Proposition~3]{Hoffmann} gives a test for reachability of each subset of size $n-1$, using permutation orbits and the excluded states of letters of rank $n-1$. We use this test in preprocessing.

For a transitive permutation group, Atkinson's algorithm~\cite{Atkinson} computes the least invariant partition identifying a given pair. We compute the same least invariant equivalence relation for arbitrary permutation actions and batches of given pairs. The local closure rules are Stallings folds~\cite[Sections~3.2--3.3]{Stallings}: transitions with the same label and a common source or target are identified. Our implementation contracts entire connected components of pending equalities. Its correctness and linear closure bound are proved in Sections~\ref{sec:correctness} and~\ref{sec:complexity}, respectively.

\section{Preliminaries}\label{sec:preliminaries}
Let $\mathcal A=(Q,\Sigma,\delta)$ be a complete deterministic automaton with $n=|Q|\ge2$ states and $\sigma=|\Sigma|\ge1$ letters; the one-state case is immediate. Write $a(q)=\delta(q,a)$, $q\varepsilon=q$, $q(wa)=a(qw)$, and $Sw=\{qw:q\in S\}$. A subset $S\subseteq Q$ is \emph{reachable} if $Qw=S$ for some $w\in\Sigma^*$.

For a unary alphabet, the reachable subsets form a chain
\[
 Q\supseteq a(Q)\supseteq a^2(Q)\supseteq\cdots,
\]
so a unary automaton with more than one state is not completely reachable. The algorithm below also produces the stated rejection output for unary inputs; the matching lower bound concerns $n,\sigma\ge2$.

For $S\subseteq Q$, write $\overline S=Q\setminus S$ and
$w^{-1}(S)=\{q\in Q:qw\in S\}$ for $w\in\Sigma^*$.
The \emph{rank} of a letter $a$ is $\rank(a)=|a(Q)|$, and its
excluded-state set is $E_a=\overline{a(Q)}$.

Since $Q$ is finite,
\[
 \begin{aligned}
 a\text{ is a permutation}
 &\Longleftrightarrow\rank(a)=n\\
 &\Longleftrightarrow E_a=\varnothing.
 \end{aligned}
\]
In this case every state has exactly one preimage under $a$.
Otherwise $a$ is \emph{singular}: at least one state is excluded
and at least one state has two or more preimages. For each singular
letter, choose states $e_a,d_a$ satisfying
\[
 e_a\in E_a,\qquad |a^{-1}(\{d_a\})|\ge2;
\]
we call $d_a$ a duplicated state.

Let $\W$ be the family of \emph{maximal witnesses}: the nonempty
unreachable subsets of maximum cardinality~\cite[Corollary~3.4]{FS}.
All members of $\W$ have the same cardinality,
which is less than $n$ since $Q$ is reachable.

Let $P\subseteq\Sigma$ be the permutation letters of $\mathcal A$,
and let $\Gamma=\langle P\rangle$ be the permutation group they
generate. Let $O_1,\ldots,O_r$ be its distinct orbits on $Q$.
For $q\in O_i$, we have $O_i=\{g(q):g\in\Gamma\}$.
Words over $P$ realize all elements of $\Gamma$,
since each generator's inverse is a positive power. If $P$ is empty,
the orbits are singletons.

The next lemma specializes the witness properties of Ferens and
Szyku\l a~\cite[Corollary~3.4 and Lemma~3.13]{FS} to maximal witnesses.
The disjointness corollary also follows from their
Lemma~3.2; we give direct proofs in the notation used here.

\begin{lemma}[Preimages of maximal witnesses]\label{lem:preimage}
Let $W\in\W$ and $u\in\Sigma^*$ with $W\subseteq Qu$.
Then
\[
 u^{-1}(W)\in\W,\qquad
 |u^{-1}(\{q\})|=1\quad(q\in W).
\]
\end{lemma}
\begin{proof}
Since $W\subseteq Qu$, each $q\in W$ has at least one
preimage under $u$, so
\[
 |u^{-1}(W)|=\sum_{q\in W}|u^{-1}(\{q\})|\ge|W|.
\]
If $Qv=u^{-1}(W)$ for a word $v$, then
$Qvu=W$, contradicting unreachability of $W$.
$u^{-1}(W)$ is unreachable. Since $W$ has maximum cardinality,
$|u^{-1}(W)|\le|W|$, so $|u^{-1}(W)|=|W|$. Hence $u^{-1}(W)\in\W$.
The displayed sum has $|W|$ terms,
each at least one, and total $|W|$. Thus, every term is one.
\end{proof}

\begin{corollary}\label{cor:witness-disjoint}
Distinct maximal witnesses $U,V\in\W$ satisfy $U\cup V=Q$.
The complements of members of $\W$ form a pairwise disjoint
family permuted by $\Gamma$, and
\[
 \sum_{W\in\W}|\overline W|\le n.
\]
\end{corollary}
\begin{proof}
For distinct $U,V\in\W$, the union $U\cup V$ is larger than $U$,
so it equals $Qw$ for some word $w$. Applying
Lemma~\ref{lem:preimage} to $U$ and $V$ shows that every state in
$Qw$ has a unique preimage under $w$, so $|Qw|=n$ and $U\cup V=Q$.
The complements are pairwise disjoint subsets of $Q$,
which gives the sum bound. For $g\in\Gamma$, applying
Lemma~\ref{lem:preimage} to a word realizing $g^{-1}$ gives
$g(W)\in\W$, and $g(\overline W)=\overline{g(W)}$.
\end{proof}

The next lemma isolates the argument based on closure under preimages
in~\cite[proof of Lemma~4.5]{FS}. Using minimum cardinality
allows the members of the family to have different sizes.

\begin{lemma}[Unreachability from preimage closure]\label{lem:closure}
Let $\mathcal F$ be a family of nonempty subsets of $Q$. If, for
every $V\in\mathcal F$ and $a\in\Sigma$,
\begin{equation}\label{eq:closure}
 E_a\subseteq V\quad\Longrightarrow\quad a^{-1}(V)\in\mathcal F,
\end{equation}
then $\overline V$ is unreachable for every member $V$ of minimum
cardinality in $\mathcal F$. In particular, if all members have
the same size, then all their complements are unreachable.
\end{lemma}
\begin{proof}
Suppose the conclusion fails. Let $m>0$ be the minimum cardinality
in $\mathcal F$, and choose a shortest word reaching the complement
of any member of size $m$. These complements differ from $Q$, so
the chosen word is nonempty; write it as $wa$, with
$Qwa=\overline V$ and $|V|=m$. Then
\[
 \begin{aligned}
 \overline V&=a(Qw)\subseteq a(Q),\\
 E_a=\overline{a(Q)}&\subseteq\overline{\overline V}=V.
 \end{aligned}
\]
Hypothesis~\eqref{eq:closure} gives $U=a^{-1}(V)\in\mathcal F$.
Every state of $Qw$ maps into $\overline V$, so
\[
 Qw\subseteq a^{-1}(\overline V)=\overline U.
\]
Since $|U|\ge m$ and a function cannot increase cardinality,
\[
 n-m=|Qwa|\le|Qw|\le n-|U|\le n-m.
\]
All inequalities are equalities, so $|U|=m$ and
$Qw=\overline U$. The shorter word $w$ reaches the complement of a
member of $\mathcal F$ of minimum cardinality, contradicting the choice of $wa$.
\end{proof}

For a finite directed graph $J$, write $u\leadsto_J v$ for directed reachability, $\SCC(J)$ for its strongly connected components, and $\Sink(J)$ for those with no edge to another component.

\begin{lemma}[Sink components]\label{lem:sinks}
Let $J$ be a finite directed graph.
\begin{enumerate}[label=\textup{(\roman*)}]
\item A nonempty vertex set $U$ closed under outgoing edges contains
a sink SCC of $J$. If $|U|$ is at most the cardinality of every sink
SCC, then $U$ is itself a sink SCC of minimum cardinality.
\item If $J'$ is obtained from $J$ by adding edges on the same vertex
set, then
\[
 \begin{aligned}
 |\SCC(J')|&\le|\SCC(J)|,\\
 |\Sink(J')|&\le|\Sink(J)|.
 \end{aligned}
\]
If an added edge has its source in a sink SCC of $J$ and its target
outside that SCC, then at least one inequality is strict.
\end{enumerate}
\end{lemma}
\begin{proof}
For (i), every path starting in $U$ stays in $U$, so every SCC
meeting $U$ is contained in $U$.
Starting in any such SCC, follow an edge to a different SCC when
possible. If an SCC were revisited, all components on that directed cycle would be mutually reachable and would form a single SCC. Each step reaches a different SCC. Since the
graph is finite, the process ends at a sink SCC $C\subseteq U$.
Under the size hypothesis, $|C|\le|U|\le|C|$,
so $U=C$ is a sink SCC of minimum cardinality.

For (ii), every path in $J$ remains a path in $J'$, so every SCC of
$J$ is contained in an SCC of $J'$. Also, every sink SCC of $J'$
is closed under the edges of $J$ and contains a sink SCC
of $J$ by (i). Distinct sink SCCs of $J'$ are disjoint and contain
distinct sink SCCs of $J$. These facts give the two inequalities.

For the strict assertion, insert the specified edge. Its source
SCC in $J$ either merges with another SCC or stops being a sink.
The remaining insertions cannot increase either count, so at least
one inequality remains strict.
\end{proof}

\subsection{Safe edges}\label{sec:safe-edges}
Call an edge $(s,t)$ \emph{safe} if, for every $W\in\W$,
\begin{equation}\label{eq:safe}
 s\in\overline W\quad\Longrightarrow\quad t\in\overline W.
\end{equation}
In a graph $J$ on $Q$ whose edges are safe, fix $W\in\W$.
By~\eqref{eq:safe}, $\overline W$ is closed under outgoing edges.
Applying this along a path gives
\begin{equation}\label{eq:safe-path}
 s\in\overline W,\quad s\leadsto_J t
 \quad\Longrightarrow\quad t\in\overline W.
\end{equation}
If an SCC $C$ meets $\overline W$, choose $s\in C\cap\overline W$.
Then
\[
 t\in C\quad\Longrightarrow\quad s\leadsto_J t
 \quad\Longrightarrow\quad t\in\overline W.
\]
$C\subseteq\overline W$: the complement is the union of
the SCCs it meets.

The action of $\Gamma$ preserves safety, since it permutes the
witness complements (Corollary~\ref{cor:witness-disjoint}).

\section{Algorithm outline}\label{sec:outline}
The algorithm first tests reachability of the subsets of size $n-1$
using the orbit criterion of Section~\ref{sec:orbit-test}. If this
test passes, it builds a directed graph $G$ of safe implications on
$Q$. Its sink SCCs determine the answer. The implementation stores
only $O(n)$ edges and maintains their component information.

The computation has four stages; Section~\ref{sec:scheme}
justifies the orbit test, update rule, and terminal criterion.
\begin{enumerate}
\item \emph{Preprocessing and orbit test} (Section~\ref{sec:orbit-test}).
Compute inverse transition lists, choose an excluded state $e_a$
and a duplicated state $d_a$ for each singular letter, and find the
orbits of the permutation letters. Apply the preliminary
criterion~\eqref{eq:orbit-test}. On failure, return the singleton
complements corresponding to states in the failing orbits.
\item \emph{Candidate generation}.
Initially $G$ is edgeless. For each singular letter $a$, create
the candidate $(e_a,d_a,a)$. For every edge $u\to v$ inserted
into $G$, create the candidate $(a(u),a(v),a)$ for each singular
letter $a$.
\item \emph{Eligible updates} (Section~\ref{sec:eligible-updates}).
For each singular letter $a$, let $V_a$ be the SCC containing $e_a$.
A candidate $(s,t,a)$ is \emph{eligible} when
\begin{equation}\label{eq:eligible}
\begin{gathered}
 V_a\in\Sink(G),\\
 E_a\cup\{s\}\subseteq V_a,\qquad t\notin V_a.
\end{gathered}
\end{equation}
For an eligible candidate, call
$\proc{AddEdge}(e_a,t)$, the component routine of
Section~\ref{sec:graphs}. It inserts edges into $G$ that make
$t$ reachable from $e_a$ and updates the component information.
The routine uses a graph $K$ on the permutation orbits to maintain
the SCCs and sink status of $G$.
Create candidates from the inserted edges as in stage~2, then
repeat the selection in the updated graph. Stop when no eligible
candidate remains.
\item \emph{Terminal components} (Section~\ref{sec:terminal-components}).
Accept if there is one SCC. Otherwise return all sink SCCs of
minimum cardinality. Their complements are exactly the maximum
unreachable sets.
\end{enumerate}

\section{The mathematical scheme}\label{sec:scheme}

\subsection{Preprocessing and orbit test}\label{sec:orbit-test}
The preprocessing determines $E_a$, the chosen states $e_a,d_a$
for each singular letter, and the permutation orbits $O_1,\ldots,O_r$.
The orbits give the following preliminary criterion.
\begin{lemma}[Reachability of subsets of size $n-1$; cf.~{\cite[Proposition~3]{Hoffmann}}]\label{lem:orbit}
The set $\overline{\{q\}}$ is reachable iff the orbit of $q$ contains the excluded state of a letter of rank $n-1$.
\end{lemma}
\begin{proof}
Suppose $Qw=\overline{\{q\}}$. Since $|Qw|=n-1<n$, the word
$w$ contains a singular letter. Write $w=uav$, where $a$ is its
last singular letter, so $v\in P^*$.
The word $v$ permutes $Q$: every state has exactly one preimage.
It preserves cardinalities and complements:
\[
 |Sv|=|S|,\qquad \overline{Sv}=(\overline S)v
 \qquad(S\subseteq Q).
\]
Since $Qua\subseteq Qa$ and $a$ is singular,
\[
 n-1=|Quav|=|Qua|\le|Qa|\le n-1.
\]
Equality gives $Qua=Qa$ and $|Qa|=n-1$,
so $E_a=\{e_a\}$, and
\[
\begin{aligned}
 \{q\}=\overline{Qw}
 &=\overline{(Qa)v}=(\overline{Qa})v\\
 &=E_av=\{e_av\}.
\end{aligned}
\]
The state $q=e_av$ lies in the orbit of $e_a$.

Conversely, suppose the orbit of $q$ contains the excluded state
$e_a$ of a letter of rank $n-1$. Words over $P$ realize $\Gamma$,
so choose $v\in P^*$ with $e_av=q$. Since $Qa=\overline{\{e_a\}}$
and $v$ preserves complements,
\[
 Qav=(Qa)v
 =\bigl(\overline{\{e_a\}}\bigr)v
 =\overline{\{e_av\}}=\overline{\{q\}}.
\]
\end{proof}

By Lemma~\ref{lem:orbit}, every subset of size $n-1$ is reachable
iff every permutation orbit contains the excluded state
of a letter of rank $n-1$. The preliminary test is
\begin{equation}\label{eq:orbit-test}
 O_i\cap\bigcup_{\rank(a)=n-1}E_a\ne\varnothing
 \qquad(1\le i\le r).
\end{equation}
The unreachable subsets of size $n-1$ are exactly
$\overline{\{q\}}$ for states $q$ in the failing orbits.
If there are any, their cardinality is maximum because $Q$ is
reachable. Reject and return $\{q\}$ for every such state $q$.
If the test passes, each orbit contains the excluded state of a
letter of rank $n-1$. Each such letter is singular and excludes
only one state, so
\begin{equation}\label{eq:orbit-bound}
 r\le\#\{a:\rank(a)=n-1\}\le\sigma-|P|,
 \qquad r\le n.
\end{equation}

\subsection{Eligible updates}\label{sec:eligible-updates}
For a candidate $(s,t,a)$ satisfying the eligibility
condition~\eqref{eq:eligible}, the corresponding implication is
$e_a\to t$. The next lemma proves it is safe.

\begin{lemma}[Safety of candidate implications]\label{lem:safety}
If the edges of $G$ are safe, then the implication $e_a\to t$
of every eligible candidate $(s,t,a)$ is safe.
\end{lemma}
\begin{proof}
Fix $W\in\W$ with $e_a\in\overline W$.
For every $v\in V_a$, we have $e_a\leadsto_Gv$.
Equation~\eqref{eq:safe-path} and eligibility give
\[
 E_a\cup\{s\}\subseteq V_a\subseteq\overline W,
 \qquad W\subseteq a(Q).
\]
If the candidate is initial, its target is $d_a$, which has at
least two preimages. Lemma~\ref{lem:preimage} gives exactly one
preimage for every state of $W$, so $t=d_a\notin W$.

Otherwise $(s,t)=(a(u),a(v))$ for an edge $(u,v)$ of $G$.
Lemma~\ref{lem:preimage} gives $a^{-1}(W)\in\W$, so safety of
$(u,v)$ gives
\[
\begin{aligned}
 s=a(u)\in\overline W
 &\Longleftrightarrow u\in\overline{a^{-1}(W)}\\
 &\Longrightarrow v\in\overline{a^{-1}(W)}\\
 &\Longleftrightarrow t=a(v)\in\overline W.
\end{aligned}
\]
In both cases, \(t\in\overline W\), so \(e_a\to t\) is safe.
\end{proof}

\subsection{Terminal components}\label{sec:terminal-components}
Call $G$ \emph{terminal} if it has no eligible candidate.
The following theorem determines the answer from its sink SCCs.
\begin{theorem}\label{thm:scheme}
Let $G$ be terminal with safe edges, and let $\V$ be its family
of sink SCCs of minimum cardinality. Suppose
\begin{equation}\label{eq:sink-permutations}
 b^{-1}(V)\in\V\qquad(b\in P,\ V\in\V).
\end{equation}
Then $G$ is strongly connected iff $\mathcal A$ is
completely reachable. Otherwise
\[
 \W=\{\overline V:V\in\V\}.
\]
\end{theorem}
\begin{proof}
\emph{Case 1: $G$ is strongly connected.}
For $W\in\W$, the nonempty set $\overline W$ must equal $Q$ by
strong connectivity and~\eqref{eq:safe-path}, contradicting
$W\ne\varnothing$. The family $\W$ is empty and the automaton is
completely reachable.

\emph{Case 2: $G$ has more than one SCC.}
To apply Lemma~\ref{lem:closure} to $\V$, fix $V\in\V$ and
$a\in\Sigma$ with $E_a\subseteq V$. We show that
$a^{-1}(V)\in\V$.
For $a\in P$, this is~\eqref{eq:sink-permutations}.

Suppose $a$ is singular. Since $e_a\in E_a\subseteq V$, we have
$V=V_a$. Put $U=a^{-1}(V)$.
Terminality applied to the initial candidate gives
$d_a\in V\cap a(Q)$, so $U\ne\varnothing$.
Applied to the candidate $(a(u),a(v),a)$ generated from an edge
$(u,v)\in E(G)$, terminality gives
\[
 u\in U\ \Longleftrightarrow\ a(u)\in V
 \ \Longrightarrow\ a(v)\in V
 \ \Longleftrightarrow\ v\in U.
\]
$U$ is closed under outgoing edges.
Since $E_a\subseteq V$, every state of $\overline V$ has a
preimage under $a$, so
\[
 |\overline U|=|a^{-1}(\overline V)|\ge|\overline V|,
 \qquad |U|\le|V|.
\]
Lemma~\ref{lem:sinks}(i) gives $U\in\V$.

All members of $\V$ have the same size, so Lemma~\ref{lem:closure}
shows that every $\overline V$, $V\in\V$, is unreachable.
These complements are nonempty because $G$ has more
than one SCC, so $\W\ne\varnothing$.
For $W\in\W$ and $V\in\V$, maximality gives
$|W|\ge|\overline V|$, so $|\overline W|\le|V|$.
The set $\overline W$ is nonempty and, by~\eqref{eq:safe-path},
closed under outgoing edges. Lemma~\ref{lem:sinks}(i) gives $\overline W\in\V$.
All complements of members of $\V$ have the same
cardinality as $W$ and are unreachable. They are exactly
the maximal witnesses.
\end{proof}

\paragraph{The orbit quotient.}
Write $\pi(q)=i$ for $q\in O_i$. The orbit quotient $G/\Gamma$
has vertices $1,\ldots,r$ and an edge $\pi(x)\to\pi(y)$ for
every edge $x\to y$ of $G$. The graph $K$ maintains
\begin{equation}\label{eq:orbit-paths}
 i\leadsto_Kj
 \quad\Longleftrightarrow\quad
 i\leadsto_{G/\Gamma}j.
\end{equation}
Write $R$ for the equivalence relation maintained by permutation
closure, and $i\sim_Kj$ when $i,j$ belong to one SCC of $K$.

\begin{lemma}[Components and the orbit quotient]\label{lem:structure}
Suppose $R$ is invariant under $\Gamma$, its classes are strongly
connected in $G$, and \eqref{eq:orbit-paths} holds. Assume
\begin{equation}\label{eq:graph-invariant}
\begin{gathered}
 (x,y)\in E(G),\qquad \pi(x)\sim_K\pi(y)\\
 \Longrightarrow\quad x\mathrel R y.
\end{gathered}
\end{equation}
Then the classes of $R$ are exactly $\SCC(G)$. Each class meets
exactly the original orbits indexed by some $S\in\SCC(K)$.
The classes over $S$ are permutation images of each other,
so they have equal cardinality.
They are sinks when $S$ is a sink. The converse holds if every
class over a nonsink SCC of $K$ has an edge leaving it.
\end{lemma}
\begin{proof}
A closed walk in $G$ projects into one SCC of $K$, so
\eqref{eq:graph-invariant} puts all its vertices in one class of $R$.
The reverse containment follows from strong connectivity of the
classes. Projecting paths also puts every class over one
$S\in\SCC(K)$.

To follow a path in $G/\Gamma$ within $S$ from a class $C$,
consider an edge represented by $u\to v$. Choose $g\in\Gamma$
carrying $u$ to a state of $C$ in the same original orbit.
By~\eqref{eq:graph-invariant} and invariance, $g(v)\in C$.
Repeating this step shows that $C$ meets every orbit indexed by $S$.
Two classes over $S$ meet a common original orbit, so a
permutation taking one chosen state to the other takes the whole
first class to the second.

If $S$ is a sink, every outgoing edge of $G$ stays over $S$ and
within its class of $R$ by~\eqref{eq:graph-invariant}.
The converse is the assumption about outgoing edges.
\end{proof}

\begin{figure}[tb]
\centering
\begin{tikzpicture}[
  x=1cm,y=1cm,>=stealth,
  state/.style={circle,draw,fill=white,minimum size=5.5mm,inner sep=0pt},
  every node/.style={font=\small},
  component/.style={draw,rounded corners=3pt,fill=black!6},
  orbit/.style={draw=blue!55!black,dashed,rounded corners=5pt},
  projection/.style={->,densely dotted,draw=blue!55!black,thick}
]
  \path[component] (-.46,1.08) rectangle (5.06,2.42);
  \path[component] (-.46,-.92) rectangle (5.06,.42);
  \path[orbit] (-.32,-1.06) rectangle (1.72,2.56);
  \path[orbit] (2.68,-1.06) rectangle (3.32,2.56);
  \path[orbit] (4.28,-1.06) rectangle (4.92,2.56);
  \node at (.7,2.89) {$O_1$};
  \node at (3,2.89) {$O_2$};
  \node at (4.6,2.89) {$O_3$};
  \node[state] (a0) at (0,2) {$a_0$};
  \node[state] (a2) at (1.4,2) {$a_2$};
  \node[state] (b0) at (3,2) {$b_0$};
  \node[state] (c0) at (4.6,2) {$c_0$};
  \node[state] (a1) at (0,0) {$a_1$};
  \node[state] (a3) at (1.4,0) {$a_3$};
  \node[state] (b1) at (3,0) {$b_1$};
  \node[state] (c1) at (4.6,0) {$c_1$};
  \draw[->] (a0) -- (a2);
  \draw[->] (a2) -- (b0);
  \draw[->] (b0) -- (c0);
  \draw[->] (c0.south) .. controls (4.6,1.15) and (0,1.15) .. (a0.south);
  \draw[->] (a1) -- (a3);
  \draw[->] (a3) -- (b1);
  \draw[->] (b1) -- (c1);
  \draw[->] (c1.south) .. controls (4.6,-.85) and (0,-.85) .. (a1.south);
  \node[right] at (5.17,1.72) {$C_0$};
  \node[right] at (5.17,-.28) {$C_1$};
  \node[left] at (-.58,1) {$G$};

  \path[component] (-.3,-3.12) rectangle (5.06,-1.84);
  \node[state] (one) at (.7,-2.35) {$1$};
  \node[state] (two) at (3,-2.35) {$2$};
  \node[state] (three) at (4.6,-2.35) {$3$};
  \draw[->] (one) -- (two);
  \draw[->] (two) -- (three);
  \draw[->] (three.south) .. controls (4.6,-3.02) and (.7,-3.02) .. (one.south);
  \draw[->] (one.north west) .. controls (.03,-1.91) and (.03,-2.79) .. (one.south west);
  \draw[projection] (.7,-1.1) -- node[right,inner sep=2pt] {$\pi$} (one);
  \draw[projection] (3,-1.1) -- node[right,inner sep=2pt] {$\pi$} (two);
  \draw[projection] (4.6,-1.1) -- node[right,inner sep=2pt] {$\pi$} (three);
  \node[left] at (-.47,-2.35) {$G/\Gamma$};
  \node[right] at (5.17,-2.55) {$S$};
\end{tikzpicture}
\caption{Orbit projection in Lemma~\ref{lem:structure}, with $r=3$.
Here $\Gamma=\langle(a_0\ a_1\ a_2\ a_3)(b_0\ b_1)(c_0\ c_1)\rangle$.
The dashed orbits have sizes $4,2,2$; $\pi$ sends each to its numbered
vertex. The shaded SCCs $C_0,C_1$ are exchanged by $\Gamma$ and both
project onto the single quotient SCC $S$. The graph $K$ maintains
this quotient's reachability. Dotted arrows denote projection.}
\label{fig:orbit-quotient}
\end{figure}
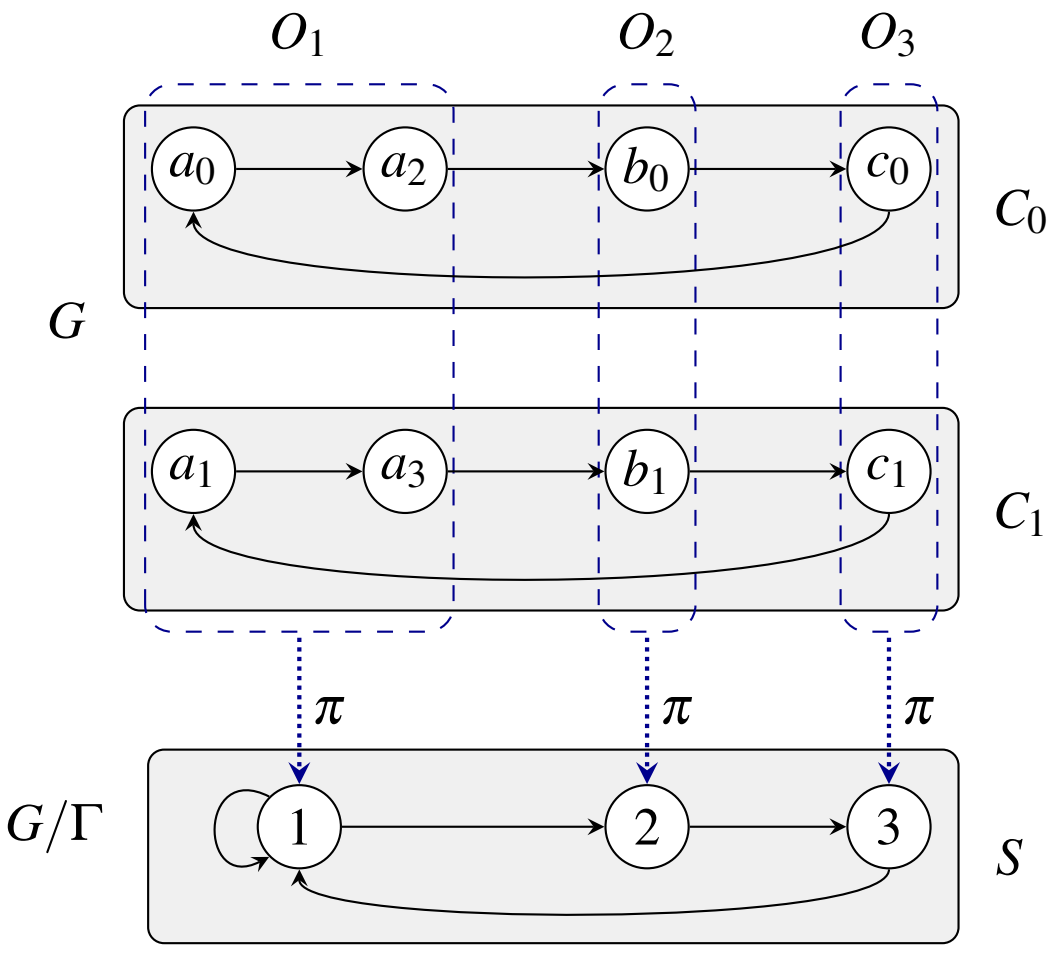

The SCCs of $K$ correspond to the permutation orbits of
SCCs of $G$ (Figure~\ref{fig:orbit-quotient}).
The component routine maintains the lemma's hypotheses
and assumption about outgoing edges (Lemma~\ref{lem:sparse}).
By invariance of $R$, every $g\in\Gamma$
sends a class over $S$ to a class over the same $S$.
The sink correspondence and preservation of cardinality imply that $\Gamma$
permutes the minimum sink SCCs, giving~\eqref{eq:sink-permutations}.

The routine processes an implication $s\to t$ only when
\[
 s\in V\in\Sink(G),\qquad t\notin V.
\]
It preserves safety when this implication is safe and creates
a path from $s$ to $t$ in $G$ (Lemma~\ref{lem:sparse}).
Such a path has an edge from $V$ to $\overline V$.
This edge was absent before the update,
because $V$ was a sink. Lemma~\ref{lem:sinks}(ii) 
strictly decreases $|\SCC(G)|+|\Sink(G)|$ at each update,
giving $O(n)$ updates altogether.
Every eligible implication meets this precondition and is safe
by Lemma~\ref{lem:safety}. Theorem~\ref{thm:scheme} 
applies when no eligible candidate remains.

\section{Implementation}\label{sec:implementation}
Section~\ref{sec:preprocessing} implements stage~1 of the outline
in Section~\ref{sec:outline}. Algorithm~\ref{alg:recognition}
implements stages~2--4:
its initial lists, $\proc{Visit}$, and pair scan generate candidates
incrementally;
its selection guard implements~\eqref{eq:eligible}; and its final
SCC search applies Theorem~\ref{thm:scheme}.
Its call to $\proc{AddEdge}$ uses Algorithm~\ref{alg:update} to
maintain the component conditions of Lemma~\ref{lem:structure};
Algorithm~\ref{alg:closure} implements that routine's permutation closure.

Component maintenance stores $G$ as outgoing adjacency lists $G[q]$,
with repeated pairs allowed. Each update inserts pairs into $G$
and returns their list. The main algorithm uses this list to refresh
candidate data before selecting the next update.

\subsection{Preprocessing and standard routines}\label{sec:preprocessing}
For each letter $a$, build the inverse-image lists $a^{-1}(\{q\})$,
$q\in Q$, by scanning its transition table. Count the empty lists
to obtain $|E_a|$ and identify the permutation letters using
$E_a=\varnothing$ (Section~\ref{sec:preliminaries}). For each singular letter, choose $e_a$ with an empty inverse
list and $d_a$ with an inverse list containing at least two entries. Retain its inverse
lists and the data $(e_a,|E_a|,d_a)$. The values $|E_a|$ and $d_a$
are needed only to initialize $\id{Missing}[a]$ and $\id{Ready}[a]$.

We use a routine $\proc{Components}$ based on Tarjan's
SCC algorithm~\cite{TarjanDFS}. It returns SCC indices,
flags indicating whether each vertex belongs to a sink SCC,
and the vertex lists of the sink SCCs.
Apply it first to the graph with edges $q\to b(q)$, $b\in P$,
and store the SCC indices in $\id{Orbit}[q]$. These are exactly the
permutation orbits, since words over $P$ realize all of $\Gamma$.
We also use $\proc{Components}$ for the graphs $K$ and $G$ below.
Lists are singly linked.
For any list $L$, the operation
$\proc{Push}(L,t)$ prepends $t$; $\proc{Pop}(L)$ removes and returns
the first entry; $\proc{Top}(L)$ reads it. These operations take constant time.
Boolean guards use short-circuit evaluation.

For every letter with $|E_a|=1$, mark $\id{Orbit}[e_a]$.
The unmarked orbits fail~\eqref{eq:orbit-test}; if any remain, return
their states as singleton complements. Otherwise initialize the
component structure using Algorithm~\ref{alg:update}. Recognition
receives this structure, the transition table, and the retained data
for the singular letters.

\begin{algorithm*}[t]
\caption{Component maintenance for a fixed permutation action.}
\label{alg:update}
\vspace{3pt}
\noindent\footnotesize
\textbf{Input:} $Q$, the permutation transition tables, and
$\id{Orbit}$.\\
\textbf{Output of an update:} a list of the edges inserted into $G$ by the update.\\
\textbf{Update precondition:} the SCC of $s$ in $G$ is a sink and does not
contain $t$.\par\smallskip
\noindent
\begin{minipage}[t]{.48\textwidth}\panel
\setcounter{linecode}{0}
\pc{\kw{procedure} $\proc{InitializeComponents}(P,\id{Orbit})$}
\pc[1]{$K\gets(\{1,\ldots,r\},\varnothing)$; $\id{Work}\gets[\,]$}
\pc[1]{\kw{for} $i=1,\ldots,r$ \kw{do}}
\pc[2]{$\id{Component}[i]\gets i$; $\id{Sink}[i]\gets\kw{true}$}
\pc[1]{\kw{for} $q\in Q$ \kw{do}}
\pc[2]{$\id{Parent}[q]\gets q$; $\id{Marked}[q]\gets\kw{false}$}
\pc[2]{$\id{Equalities}[q]\gets[\,]$; $G[q]\gets[\,]$}
\pc[1]{\kw{for} $b\in P$, $q\in Q$ \kw{do}}
\pc[2]{$\id{Out}[b,q]\gets b(q)$; $\id{In}[b,b(q)]\gets q$}
\smallskip
\pc{\kw{procedure} $\proc{Representative}(q)$}
\pc[1]{\kw{if} $\id{Parent}[q]\ne q$ \kw{then}}
\pc[2]{$\id{Parent}[q]\gets\proc{Representative}(\id{Parent}[q])$}
\pc[1]{\kw{return} $\id{Parent}[q]$}
\smallskip
\pc{\kw{procedure} $\proc{Outgoing}(u,t)$}
\pc[1]{\kw{if} $\id{Marked}[u]$ \kw{then return}}
\pc[1]{$\id{Marked}[u]\gets\kw{true}$; $\proc{Push}(\id{Pairs},(u,t))$}
\pc[1]{\kw{for} $b\in P$ \kw{do}}
\pc[2]{$\proc{Outgoing}(\id{Out}[b,u],b(t))$}
\end{minipage}\hfill
\begin{minipage}[t]{.49\textwidth}\panel
\pc{\kw{procedure} $\proc{AddEdge}(s,t)$}
\pc[1]{$\id{Pairs}\gets[\,]$}
\pc[1]{$i\gets\id{Orbit}[s]$; $j\gets\id{Orbit}[t]$}
\pc[1]{\kw{if} $\id{Component}[i]\ne\id{Component}[j]$ \kw{then}}
\pc[2]{$\proc{Push}(K[i],j)$}
\pc[2]{$(\id{Component},\id{Sink},\_)\gets\proc{Components}(K)$}
\pc[2]{\kw{if} $\id{Component}[i]=\id{Component}[j]$ \kw{then}}
\pc[3]{\kw{for} $q\in Q$ \kw{do} $\proc{Representative}(q)$}
\pc[3]{\kw{for} $x\in Q$, $y\in G[x]$ \kw{do}}
\pc[4]{\kw{if} $\id{Component}[\id{Orbit}[x]]=\id{Component}[\id{Orbit}[y]]$ \kw{then}}
\pc[5]{$\proc{AddPair}(\id{Parent}[x],\id{Parent}[y])$}
\pc[1]{\kw{if} $\id{Component}[i]=\id{Component}[j]$ \kw{then}}
\pc[2]{$\proc{AddPair}(\proc{Representative}(s),\allowbreak\ \proc{Representative}(t))$}
\pc[2]{$\proc{Close}()$}
\pc[1]{\kw{else}}
\pc[2]{$\proc{Outgoing}(\proc{Representative}(s),t)$}
\pc[1]{\kw{for} $(u,v)\in\id{Pairs}$ \kw{do}}
\pc[2]{$\proc{Push}(G[u],v)$; $\id{Marked}[u]\gets\kw{false}$}
\pc[1]{\kw{return} $\id{Pairs}$}
\smallskip
\noindent
An underscore denotes an unused value.
$\proc{AddPair}$ queues equalities without changing the classes;
the scan of $G$ finishes before $\proc{Close}$ changes any class.
List operations are defined in Section~\ref{sec:preprocessing}.
\end{minipage}
\vspace{3pt}
\end{algorithm*}

\begin{algorithm*}[t]
\caption{Recognition after preprocessing. Each complete pass performs at most one update.}\label{alg:recognition}
\vspace{3pt}
\noindent\footnotesize
\textbf{Input:} the transition table, singular letters $\Sigma\setminus P$,
their inverse-image lists and data $(e_a,|E_a|,d_a)$, and the initialized
component structure of Algorithm~\ref{alg:update}.\\
\textbf{Precondition:} $n>1$ and test~\eqref{eq:orbit-test} has passed.\par\smallskip
\noindent
\begin{minipage}[t]{.49\textwidth}\panel
\setcounter{linecode}{0}
\pc{\kw{procedure} $\proc{Visit}(a,q)$}
\pc[1]{\kw{if} $\id{Reached}[a,q]$ \kw{then return}}
\pc[1]{$\id{Reached}[a,q]\gets\kw{true}$}
\pc[1]{\kw{if} $a^{-1}(\{q\})=\varnothing$ \kw{then} $\id{Missing}[a]\gets\id{Missing}[a]-1$}
\pc[1]{\kw{for} $x\in a^{-1}(\{q\})$, $y\in G[x]$ \kw{do}}
\pc[2]{$\proc{Push}(\id{Ready}[a],a(y))$}
\pc[1]{\kw{for} $v\in G[q]$ \kw{do} $\proc{Visit}(a,v)$}
\smallskip
\pc{\kw{main}}
\pc{$\id{Pairs}\gets[\,]$}
\pc{\kw{for} $a\in\Sigma\setminus P$ \kw{do}}
\pc[1]{$\id{Ready}[a]\gets[d_a]$; $\id{Missing}[a]\gets|E_a|$}
\pc[1]{\kw{for} $q\in Q$ \kw{do} $\id{Reached}[a,q]\gets\kw{false}$}
\pc{\kw{repeat}}
\pc[1]{$\id{Updated}\gets\kw{false}$}
\end{minipage}\hfill
\begin{minipage}[t]{.49\textwidth}\panel
\pc[1]{\kw{for} $a\in\Sigma\setminus P$ \kw{do}}
\pc[2]{$\proc{Visit}(a,e_a)$}
\pc[2]{\kw{for} $(u,v)\in\id{Pairs}$ \kw{do}}
\pc[3]{\kw{if} $\id{Reached}[a,u]$ \kw{then} $\proc{Visit}(a,v)$}
\pc[3]{\kw{if} $\id{Reached}[a,a(u)]$ \kw{then}}
\pc[4]{$\proc{Push}(\id{Ready}[a],a(v))$}
\pc[2]{\kw{while} $\id{Ready}[a]\ne[\,]$ and $\id{Reached}[a,\proc{Top}(\id{Ready}[a])]$ \kw{do}}
\pc[3]{$\proc{Pop}(\id{Ready}[a])$}
\pc[2]{\kw{if} $\id{Missing}[a]=0$ and $\id{Ready}[a]\ne[\,]$ and $\id{Sink}[\id{Orbit}[e_a]]$ \kw{then}}
\pc[3]{$(s,t)\gets(e_a,\proc{Top}(\id{Ready}[a]))$; $\id{Updated}\gets\kw{true}$}
\pc[1]{\kw{if} $\id{Updated}$ \kw{then} $\id{Pairs}\gets\proc{AddEdge}(s,t)$}
\pc{\kw{until not} $\id{Updated}$}
\pc{$(\_,\_,\V)\gets\proc{Components}(G)$}
\pc{\kw{if} $\V=\{Q\}$ \kw{then return} accept}
\pc{\kw{return} $(\text{reject},\ \operatorname*{arg\,min}_{V\in\V}|V|)$}
\smallskip
\noindent
The test $\V=\{Q\}$ means that the returned family consists of one
sink list of $n$ states. The final $\arg\min$ counts each list once
and returns all minimizing lists.
\end{minipage}
\vspace{3pt}
\end{algorithm*}

\subsection{Permutation closure}\label{sec:fold}
Given pairs of states, we maintain the least equivalence relation
containing them and preserved by every permutation letter. Store each
current class as a rooted tree in an array $\id{Parent}$, with its root
as representative. Initially
\[
 \id{Parent}[q]=q\qquad(q\in Q).
\]
The procedure $\proc{Representative}$ follows parents to the root and
redirects every visited state to that root (path compression).
Contracting a set $C$ of current representatives to $u\in C$ sets
$\id{Parent}[v]=u$ for $v\in C\setminus\{u\}$.

Retain at most one incoming and one outgoing transition labeled $b$ at
each representative, with other endpoints stored in $\id{In}[b,u]$
and $\id{Out}[b,u]$. Initially these are the transitions
$q\xrightarrow{b}b(q)$; slots may become empty during closure.
Algorithm~\ref{alg:closure} implements $\proc{AddPair}$ and $\proc{Close}$.
The lists $\id{Equalities}[q]$ give the adjacency of an undirected graph
of pending equalities, and $\id{Work}$ lists vertices to examine.
$\proc{AddPair}$ inserts both adjacency entries and schedules one
endpoint; pairs $(x,x)$ are ignored.

Each closure iteration first searches all pending connected components.
Each search keeps its first vertex $u$ as root,
links each vertex $w$ to $u$ when first discovered, and adds 
$u\to w$ and $w\to u$ to $\id{Pairs}$. The array $\id{Vertices}$ collects the representatives processed
by these searches; their marks are then cleared.

\begin{figure}[tb]
\centering
\begin{tikzpicture}[
  x=1.15cm,y=1cm,>=stealth,
  every node/.style={font=\small},
  state/.style={circle,draw,fill=white,minimum size=5mm,inner sep=0pt},
  merged/.style={draw,rounded corners=2pt,fill=black!6,inner sep=3pt}
]
  \node at (2.05,1.05) {(a) Common source};
  \node[state] (x) at (0,0) {$x$};
  \node[state] (y) at (1.15,.46) {$y$};
  \node[state] (z) at (1.15,-.46) {$z$};
  \draw[->] (x) -- node[above left,inner sep=1pt] {$b$} (y);
  \draw[->] (x) -- node[below left,inner sep=1pt] {$b$} (z);
  \node at (1.95,0) {$\Longrightarrow$};
  \node[state] (xo) at (2.75,0) {$x$};
  \node[merged] (yz) at (4.1,0) {$y,z$};
  \draw[->] (xo) -- node[above] {$b$} (yz);

  \node at (2.05,-1.15) {(b) Common target};
  \node[state] (xi) at (0,-1.74) {$x$};
  \node[state] (yi) at (0,-2.66) {$y$};
  \node[state] (zi) at (1.15,-2.2) {$z$};
  \draw[->] (xi) -- node[above right,inner sep=1pt] {$b$} (zi);
  \draw[->] (yi) -- node[below right,inner sep=1pt] {$b$} (zi);
  \node at (1.95,-2.2) {$\Longrightarrow$};
  \node[merged] (xy) at (2.75,-2.2) {$x,y$};
  \node[state] (zo) at (4.1,-2.2) {$z$};
  \draw[->] (xy) -- node[above] {$b$} (zo);
\end{tikzpicture}
\caption{Permutation folds: (a) queues $(y,z)$, (b) queues
$(x,y)$. Right: the quotient after identification. The arrows
are stored transitions labeled $b$, not edges of $G$.}
\label{fig:folds}
\end{figure}
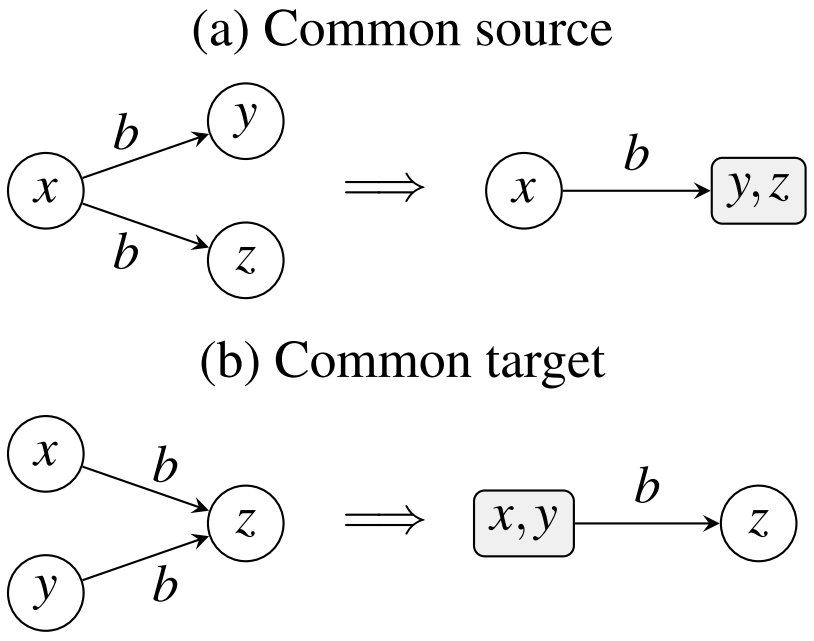

All pending components are contracted before transitions are restored,
with each affected root pointing directly to its survivor. For each
$b\in P$, copy the incident transitions labeled $b$ as endpoint pairs
and clear both stored entries of each copied transition. No further
contractions occur while the labels are processed, so $\id{Parent}[x]$
is the current root of every copied endpoint $x$. Replace the endpoints
by these roots and restore the transitions, queuing the equalities shown
in Figure~\ref{fig:folds} for the next iteration.

\begin{algorithm*}[t]
\caption{Permutation closure for queued state pairs.}
\label{alg:closure}
\vspace{3pt}
\noindent\footnotesize
\textbf{Precondition:} pairs are queued through $\proc{AddPair}$ at
current representatives.\\
\textbf{Shared data:} $\id{Equalities}[q]$ lists the neighbors of $q$
in the graph of pending equalities; $\id{Work}$ lists vertices to examine.
These lists are initialized once by Algorithm~\ref{alg:update}.
The list $\id{Pairs}$ collects the output of the current component update.
An empty transition slot is denoted by $\bot$.\par\smallskip
\noindent
\begin{minipage}[t]{.48\textwidth}\panel
\setcounter{linecode}{0}
\pc{\kw{procedure} $\proc{AddPair}(x,y)$}
\pc[1]{\kw{if} $x=y$ \kw{then return}}
\pc[1]{$\proc{Push}(\id{Equalities}[x],y)$;
  $\proc{Push}(\id{Equalities}[y],x)$}
\pc[1]{$\proc{Push}(\id{Work},x)$}
\smallskip
\pc{\kw{procedure} $\proc{Close}()$}
\pc[1]{\kw{while} $\id{Work}\ne[\,]$ \kw{do}}
\pc[2]{$\id{Vertices}\gets[\,]$; $k\gets1$}
\pc[2]{\kw{while} $\id{Work}\ne[\,]$ \kw{do}}
\pc[3]{$u\gets\proc{Pop}(\id{Work})$}
\pc[3]{\kw{if} $\id{Equalities}[u]=[\,]$ \kw{then continue}}
\pc[3]{$\id{Marked}[u]\gets\kw{true}$; append $u$ to $\id{Vertices}$}
\pc[3]{\kw{while} $k\le|\id{Vertices}|$ \kw{do}}
\pc[4]{$v\gets\id{Vertices}[k]$; $k\gets k+1$}
\pc[4]{\kw{while} $\id{Equalities}[v]\ne[\,]$ \kw{do}}
\pc[5]{$w\gets\proc{Pop}(\id{Equalities}[v])$}
\pc[5]{\kw{if} $\id{Marked}[w]$ \kw{then continue}}
\pc[5]{$\id{Marked}[w]\gets\kw{true}$; $\id{Parent}[w]\gets u$}
\pc[5]{append $w$ to $\id{Vertices}$}
\pc[5]{$\proc{Push}(\id{Pairs},(u,w))$; $\proc{Push}(\id{Pairs},(w,u))$}
\pc[2]{\kw{for} $v\in\id{Vertices}$ \kw{do} $\id{Marked}[v]\gets\kw{false}$}
\end{minipage}\hfill
\begin{minipage}[t]{.49\textwidth}\panel
\pc[2]{\kw{for} $b\in P$ \kw{do}}
\pc[3]{$\id{Records}\gets[\,]$}
\pc[3]{\kw{for} $v\in\id{Vertices}$ \kw{do}}
\pc[4]{\kw{if} $\id{Out}[b,v]\ne\bot$ \kw{then}}
\pc[5]{$y\gets\id{Out}[b,v]$; $\proc{Push}(\id{Records},(v,y))$}
\pc[5]{$\id{Out}[b,v]\gets\bot$; $\id{In}[b,y]\gets\bot$}
\pc[4]{\kw{if} $\id{In}[b,v]\ne\bot$ \kw{then}}
\pc[5]{$x\gets\id{In}[b,v]$; $\proc{Push}(\id{Records},(x,v))$}
\pc[5]{$\id{Out}[b,x]\gets\bot$; $\id{In}[b,v]\gets\bot$}
\pc[3]{\kw{for} $(x,y)\in\id{Records}$ \kw{do}}
\pc[4]{$x\gets\id{Parent}[x]$; $y\gets\id{Parent}[y]$}
\pc[4]{\kw{if} $\id{Out}[b,x]\ne\bot$ \kw{then}}
\pc[5]{$\proc{AddPair}(y,\id{Out}[b,x])$}
\pc[4]{\kw{else if} $\id{In}[b,y]\ne\bot$ \kw{then}}
\pc[5]{$\proc{AddPair}(x,\id{In}[b,y])$}
\pc[4]{\kw{else}}
\pc[5]{$\id{Out}[b,x]\gets y$; $\id{In}[b,y]\gets x$}
\smallskip
\noindent
$\id{Vertices}$ is a reusable array of capacity $n$ with a stored length;
assigning $[\,]$ resets the length. $\id{Records}$ is a list of endpoint
pairs for the current letter.
Repeated pending pairs are allowed.

\end{minipage}
\vspace{3pt}
\end{algorithm*}
\subsection{Component maintenance}\label{sec:graphs}
The operation $\proc{AddEdge}(s,t)$ processes an implication whose
source belongs to a sink SCC of $G$ and whose target lies outside
that SCC. It inserts edges into $G$, updates the component structure,
and returns the inserted pairs for candidate processing. The
stored classes and sink flags describe $G$ when the call returns.

The graph $K$ organizes component updates and sink queries using
the original permutation orbits. Its vertex set is
$\{1,\ldots,r\}$, with vertex $i$ representing $O_i$, and it is
initially edgeless. Store
\[
\begin{aligned}
 \id{Component}[i]&=\text{the SCC index of orbit $i$ in $K$},\\
 \id{Sink}[i]&\quad\Longleftrightarrow\quad\text{that SCC is a sink}.
\end{aligned}
\]
An update $(s,t)$ adds $\id{Orbit}[s]\to\id{Orbit}[t]$ to $K$ only
when these vertices are in distinct SCCs, then recomputes the two
arrays. The value $\id{Sink}[\id{Orbit}[q]]$ gives the sink status
of the class containing $q$.

If SCCs of $K$ merge, call $\proc{Representative}(q)$
for every $q\in Q$ to store its representative in $\id{Parent}[q]$.
Scan $G$ and queue the equality of
the endpoints of every edge whose orbit endpoints now share an SCC
of $K$. If the supplied pair $(s,t)$ has both orbit endpoints in
one SCC, queue its equality and call $\proc{Close}$; otherwise run
$\proc{Outgoing}$.

The recursive procedure $\proc{Outgoing}(u,t)$ searches the induced
permutation action from representative $u$, while its second argument
follows the original transition table. Every visited
representative is the source of a returned pair. The final scan of
$\id{Pairs}$ inserts the returned pairs into $G$ and clears all marks
set by that search. Closure clears its marks by scanning
$\id{Vertices}$ after each iteration.

\subsection{Candidates and recognition}\label{sec:queues}
For each singular letter $a$, maintain Boolean flags
$\id{Reached}[a,q]$, initially false. Before testing that letter's
candidates, refresh its row so that
\begin{equation}\label{eq:reached}
 \id{Reached}[a,q]\quad\Longleftrightarrow\quad e_a\leadsto_Gq.
\end{equation}
The counter
\begin{equation}\label{eq:missing}
 \id{Missing}[a]
 =\bigl|\{q\in E_a:\neg\id{Reached}[a,q]\}\bigr|
\end{equation}
starts at $|E_a|$. When $\id{Reached}[a,q]$ first becomes true, decrement the
counter exactly when its inverse list $a^{-1}(\{q\})$ is empty.
The list $\id{Ready}[a]$ starts at $[d_a]$ and stores targets of
candidates whose sources are reachable from $e_a$.

Each pass receives the list $\id{Pairs}$ of edges inserted by the
previous component update, with an empty list for the first pass.
The graph already contains the whole list. To refresh $a$,
call $\proc{Visit}(a,e_a)$, then scan $\id{Pairs}$. For each pair
$u\to v$, call $\proc{Visit}(a,v)$ if $u$ is reached, and add
$a(v)$ to $\id{Ready}[a]$ if $a(u)$ is reached.

The recursive procedure $\proc{Visit}$ returns immediately at a
reached state. Otherwise it marks $q$, updates $\id{Missing}[a]$,
generates the candidates with image source $q$, and visits the
out-neighbors of $q$. The inverse lists identify these candidates:
\[
 x\in a^{-1}(\{q\}),\qquad y\in G[x]
 \quad\Longrightarrow\quad a(y)\in\id{Ready}[a].
\]
The pair scan and the recursive visits may insert the same target;
repeated entries are allowed.

After the refresh, remove reached targets from the head of
$\id{Ready}[a]$. Since no directed path leaves a sink SCC,
\begin{equation}\label{eq:sink-reached}
 V_a\in\Sink(G)\quad\Longrightarrow\quad
 \bigl(\id{Reached}[a,q]\Longleftrightarrow q\in V_a\bigr).
\end{equation}
If $\id{Missing}[a]=0$, an unreached target remains, and
$V_a$ is a sink, record the update from $e_a$ to that target.
The graph remains fixed throughout the pass, so the last selected
candidate still satisfies~\eqref{eq:eligible} at its end.
Perform its update and use the returned list in the next pass. If no letter records an update,
terminate.

A final SCC search in $G$ returns its sink components. Accept when
this family is $\{Q\}$; otherwise return all its members of minimum
cardinality.

\section{Correctness of the implementation}\label{sec:correctness}
Section~\ref{sec:terminal-components} reduces correctness to safety,
the component conditions of Lemma~\ref{lem:structure}, and exact
eligibility checks. We verify the component routines under their
stated update precondition. The final theorem verifies selection and applies the
mathematical scheme.

\subsection{Permutation closure}
\begin{lemma}[Correctness of permutation closure]\label{lem:fold}
Starting from the initialized structure, each call to $\proc{Close}$
with pairs queued at current representatives terminates and maintains
the least equivalence relation invariant under $\Gamma$ and containing
all supplied pairs.
After each call, the stored transitions give the induced permutation
action on the classes.
\end{lemma}
\begin{proof}
We induct on calls, starting from singleton classes.

\emph{Termination.}
At the start of each iteration, the endpoints of transitions and pending pairs
are current roots. The pending searches link every root in a component
directly to its surviving root. For each label, all incident transitions
are detached before any is restored, and no further contraction occurs
until all labels have been processed. Replacing each copied endpoint by its parent
restores the endpoint condition. Every nonempty iteration retires a root,
so the procedure terminates.

\emph{Leastness.}
Fix a partition invariant under $\Gamma$ that identifies all supplied pairs.
Write $[x]$ for the part containing $x$, with the induced action
of each letter $b$. By induction, each class at entry to the call lies in one part,
and every stored transition satisfies
\[
 x\xrightarrow{b}y
 \quad\Longrightarrow\quad [y]=b([x]).
\]
Copying transitions and replacing endpoints by their
representatives preserve this identity.
Since $b$ is bijective, both folds in Figure~\ref{fig:folds}
queue pairs within one part. Contractions never cross
its parts.

\emph{Induced action.}
In the final partition, replacing endpoints by representatives leaves classes unchanged.
Each discarded transition coincides with the retained transition because the queued equality is eventually satisfied.
Thus the final slots contain exactly the images of the original transitions.
Every class has an incoming and outgoing transition of each label because the letters are permutations; the slots ensure uniqueness.
These transitions give the induced permutation action.
The partition identifies all supplied pairs, and by leastness, is the least invariant partition with this property.
\end{proof}

\subsection{Component maintenance}\label{sec:sparse}
\begin{lemma}[Correctness of component maintenance]\label{lem:sparse}
After each call to $\proc{AddEdge}$ satisfying its update
precondition, the conditions of
Lemma~\ref{lem:structure}, including its assumption about outgoing edges,
hold. The stored classes and sink flags describe $G$.
The call creates $s\leadsto_Gt$ and preserves safety of $G$
when the supplied implication is safe.
\end{lemma}
\begin{proof}
Induct on calls, starting with singleton classes and edgeless graphs.
Write $G_0$ for the graph at entry. After updating $K$,
\[
 i\leadsto_Kj
 \quad\Longleftrightarrow\quad
 i\leadsto_{(G_0+(s,t))/\Gamma}j.
\]
An omitted pair lies within an SCC and does not change reachability.

\emph{Classes and edges.}
Each class at entry and each pair initially queued for $\proc{Close}$
lies over one SCC of the updated $K$. The unions of original orbits
indexed by these SCCs form a partition invariant under $\Gamma$, so
Lemma~\ref{lem:fold} keeps every resulting class in one of its parts.
The bidirectional contraction pairs make each resulting class strongly
connected in $G$. When SCCs of $K$ merge, the representative sweep and
scan identify the endpoints of every edge of $G_0$ whose projected
endpoints lie in one resulting SCC. Otherwise
\eqref{eq:graph-invariant} already applies to the edges of $G_0$
with projected endpoints in one SCC of $K$.
The current internal pair is queued explicitly.
The inserted contraction edges have equivalent endpoints.

For an external pair no classes change. Each call
$\proc{Outgoing}(u,z)$ satisfies, for some $w\in P^*$,
\[
\begin{gathered}
 u\mathrel R sw,\qquad z=tw,\\
 \pi(u)\sim_K\pi(s),\qquad \pi(z)=\pi(t).
\end{gathered}
\]
Since $\pi(s)\leadsto_K\pi(t)$, the projected endpoints of each
returned pair are joined by a path in $K$ and lie in distinct SCCs.
These pairs preserve~\eqref{eq:graph-invariant}.
Every inserted edge has projected endpoints joined by a path in $K$.
Conversely, $s$ reaches $t$ in $G$ by internal identification
or the edge from the representative of $s$ to $t$ produced by
$\proc{Outgoing}$. Paths in $G_0$ persist, so
\eqref{eq:orbit-paths} holds for the updated $G$.

\emph{Sinks.}
By the update precondition and the inductive sink flags, every
edge inserted into $K$ starts in a sink SCC. Inductively, each SCC
of $K$ has edges to at most one other SCC. If the target can reach
the source before insertion, the unique sequence of SCCs along that route merges
into a sink SCC. Otherwise no SCCs merge, and only the source
acquires an outgoing neighbor.
Every pair initially queued at distinct roots lies over a sink
of the updated $K$, so the same holds for every class merger.
A class over a nonsink is unchanged. It retains an outgoing edge or lies over
the source of the current external update. In the latter case,
transitivity in the inductive Lemma~\ref{lem:structure} makes
$\proc{Outgoing}$ visit every such class and return an outgoing
edge for insertion into $G$. The lemma now identifies the stored classes and sink flags
with those of $G$.

\emph{Safety.}
Assume $G_0$ and $s\to t$ are safe, and put
$Z=\overline{\bigcup_{W\in\W}\overline W}$.
By Corollary~\ref{cor:witness-disjoint}, the witness complements
and $Z$, when nonempty, form a partition invariant under $\Gamma$.
The classes at entry lie in its parts by~\eqref{eq:safe-path}, and
\[
\begin{aligned}
 x\to y\text{ is safe}
 \quad\Longleftrightarrow\quad& x\in Z\\
 &{}\lor\bigl(\exists W\in\W:\ x,y\in\overline W\bigr).
\end{aligned}
\]
A safe edge between parts goes from $Z$ into a complement.
Since $Z$ and $\overline Z$ are unions of original orbits,
no projected path returns. Edges of $G_0+(s,t)$ projecting
inside an SCC of $K$ stay in parts, as do their representative
endpoints. Lemma~\ref{lem:fold} keeps the resulting classes in parts,
making contraction edges safe.
For an external output $u\to z$, strong connectivity of the
class at entry and the selected implication give
\[
 u\leadsto_{G_0}sw
 \xrightarrow{\text{safe}}tw=z.
\]
The last step is a permutation image of the safe selected
implication, so the output is safe as well.
\end{proof}

\subsection{Verifying the scheme}
\begin{theorem}\label{thm:implementation-correct}
After the preliminary test passes, Algorithm~\ref{alg:recognition}
terminates. Its final graph satisfies Theorem~\ref{thm:scheme},
so it recognizes complete reachability and returns the stated
family of complements on rejection.
\end{theorem}
\begin{proof}
We induct on complete passes, maintaining the conditions of
Lemma~\ref{lem:sparse} and safety of $G$. They hold initially,
with singleton classes and edgeless graphs.

\emph{Eligibility and terminality.}
For each singular letter $a$, $\proc{Visit}$ marks only states
reachable from $e_a$. An edge $u\to v$ present at the first visit
to $u$ is scanned by that visit; an edge inserted later is handled
by its pair scan. Before the letter is tested, the reached
states contain $e_a$ and are closed under outgoing edges.
This proves~\eqref{eq:reached}.

The same order argument at the image source $a(u)$ verifies
candidate generation: inverse lists handle edges present at its
first visit, and pair scans handle later edges. Together with the
initial entry $d_a$, this queues the target of every candidate
whose source is reached. Every queued entry has this origin,
and only reached targets are removed. After pruning,
$\id{Ready}[a]$ is nonempty exactly when a candidate has a reached
source and an unreached target; its head is such a target.

Each reached excluded state decrements $\id{Missing}[a]$ exactly
once, proving~\eqref{eq:missing}. Lemma~\ref{lem:sparse} gives
the correct sink flags; together with~\eqref{eq:sink-reached}, they
make the selection guard exactly
\eqref{eq:eligible}. The graph is fixed during a pass, so the last
selected candidate remains eligible. If none is selected, $G$ is terminal.
Otherwise Lemma~\ref{lem:safety} shows that the selected implication
is safe, so Lemma~\ref{lem:sparse} preserves the induction hypotheses.
Lemma~\ref{lem:structure} gives~\eqref{eq:sink-permutations}.

\emph{Termination and output.}
All component calls and graph searches terminate.
Section~\ref{sec:terminal-components} bounds the number of updates by $O(n)$.
Every nonterminal pass performs one update, so the algorithm terminates.
Its final graph is terminal, safe, and satisfies
\eqref{eq:sink-permutations}. Theorem~\ref{thm:scheme} gives the
answer and the complete rejection output.
\end{proof}

\section{Time and space complexity}\label{sec:complexity}
The input is an indexed transition table with one machine word per entry.
Algorithms are deterministic, and time and working space are measured on a word RAM with
words of $\Theta(\log(\sigma n))$ bits, addition, subtraction, comparisons,
shifts, and bit operations. On inputs passing the preliminary test,
\eqref{eq:orbit-bound} gives $r\le\min(n,\sigma)$; we use this
bound below.

\subsection{Component maintenance}
\begin{lemma}[Cost of component maintenance]\label{lem:maintenance-cost}
For an automaton passing the preliminary test~\eqref{eq:orbit-test},
component maintenance processes any sequence of calls satisfying
the update precondition of $\proc{AddEdge}$ in
$O(\sigma n)$ total time. The sequence has $O(n)$ updates and returns
$O(n)$ directed pairs, counting repetitions.
\end{lemma}

\begin{proof}
\emph{Updates and the graph $K$.}
By Lemma~\ref{lem:sinks}(ii), such a sequence has $O(n)$ updates.
The same lemma gives $O(r)$ inserted edges in $K$, since each goes
from a sink SCC to outside it. Each recomputation scans $r$ vertices
and $O(r)$ edges, for a total time of $O(r^2)=O(\sigma n)$.

\emph{Pair production and outgoing searches.}
Contractions return two pairs per retired root, giving $O(n)$ pairs.
Whenever $\proc{Outgoing}$ runs, the state SCCs are unchanged by
the update, and each visited SCC stops being a sink. The number
of sink SCCs never increases, so there are $O(n)$ such visits
altogether. Each visit produces one pair and takes $O(\sigma)$
traversal work; its second coordinate is an original state, so
$b(t)$ is one transition-table lookup. The stored graph satisfies
\[
 \sum_{q\in Q}|G[q]|=O(n),
\]
counting repeated stored edges. Total outgoing traversal work is
$O(\sigma n)$, and inserting the returned pairs and clearing their
source marks take $O(n)$ time.

\emph{Scans after mergers in $K$.}
There are $O(r)$ such mergers. Before each scan, the calls
$\proc{Representative}(q)$ for all $q\in Q$ take $O(n)$ time.
Each query makes at most two calls that leave a parent unchanged;
all other calls change a parent from a nonroot to a root.
No contraction intervenes, so each state undergoes this change
at most once. The $n$ queries thus make at most $3n$ calls.
The next scan takes
$O(n+\sum_q|G[q]|)=O(n)$ time. Since $r\le\sigma$, these sweeps
and scans cost $O(\sigma n)$ in total.

A stored edge queues a nontrivial equality in these scans at most
once. After that closure, its endpoints have the same representative
and remain equivalent. The scans queue $O(n)$ nontrivial
pairs; the selected update pairs contribute another $O(n)$.

\emph{Permutation closure.}
Let $C$ range over the pending connected components processed in all
iterations. Since $\proc{AddPair}$ ignores equal endpoints, each has
$|C|\ge2$ and retires $|C|-1$ representatives.
Only $O(n)$ representatives can be retired, so
\[
 \sum_C|C|\le2\sum_C(|C|-1)=O(n).
\]
Each processed representative causes $O(\sigma)$ slot inspections;
marking and linking it take $O(1)$ work.
Each copied record takes constant time and creates at most one
pending pair; every pending adjacency entry and $\id{Work}$ entry
is processed once. Together with $O(n)$ nontrivial input pairs,
$O(n)$ calls, and array initialization, this gives $O(\sigma n)$ time.
Calls that ignore a scanned pair with equal endpoints were already
counted in the graph scans.

\emph{Other representative queries.}
Every parent path stays within its current class $C$, so a
representative query costs $O(|C|)$. There are $O(r)$ updates whose
orbit endpoints start in different SCCs of $K$. Apart from the
full sweeps already counted, each makes at most two queries.
Since $r\le\sigma$, these cost $O(\sigma n)$ altogether.

At every remaining update, the selected states lie in distinct
classes $C,D$ over one SCC of $K$. By Lemma~\ref{lem:structure},
every class $B$ over that SCC before the update equals $g(C)$ for
some $g\in\Gamma$. Invariance joins $B$ to the distinct class $g(D)$,
so every resulting class there contains at least two old classes.

Fix an original orbit $O_i$. By invariance and transitivity, its
nonempty intersections with current classes have a common size,
which never decreases. At every remaining update whose endpoint classes
meet $O_i$, every old class over that SCC meets $O_i$, so the size
at least doubles. Sum the query bounds by original orbit using
\[
 |C|=\sum_{i=1}^{r}|C\cap O_i|.
\]
For each $O_i$, at most two queries contribute a nonzero term
per update. The common sizes at successive such updates at least
double and are bounded by $|O_i|$. A geometric series therefore
bounds the total for $O_i$ by $O(|O_i|)$.
Summing over the original orbits gives $O(n)$ for these queries.
Together with the earlier bounds, this proves $O(\sigma n)$
total time.
\end{proof}

\subsection{The full implementation}
\begin{theorem}\label{thm:upper}
For $n,\sigma\ge2$, the implementation takes $O(\sigma n)$ time
and $\Theta(\sigma n)$ working space in the worst case. Its output
lists at most $n$ states.
\end{theorem}
\begin{proof}
\emph{Preprocessing.}
Each letter's inverse lists contain $n$ entries. Building them,
counting empty lists, and choosing $e_a,d_a$ for singular letters
take $O(n)$ time and space per letter. The orbit search uses $n$
vertices and at most $\sigma n$ transition entries, taking
$O(\sigma n)$ time~\cite{TarjanDFS}. Test~\eqref{eq:orbit-test} takes $O(\sigma+n)$
time. Initializing the remaining data also takes $O(\sigma n)$,
so preprocessing takes $O(\sigma n)$ time and space.

\emph{Reachability and candidate lists.}
Every nonterminal pass performs one update, so there are $O(n)$
passes. Their letter scans, eligibility tests, and update assignments
take $O(\sigma n)$ time and make $O(\sigma n)$ calls to
$\proc{Visit}(a,e_a)$. Each returned pair is stored in $G$ once and
scanned once for every singular letter. There are $O(n)$ such pairs
by Lemma~\ref{lem:maintenance-cost}, including repetitions.

For each singular letter, $\proc{Visit}$ marks each state at most
once, updates $\id{Missing}[a]$ if necessary, and scans its outgoing
edges then. A later outgoing edge is handled by its pair scan.
The reachability work is 
\[
 O\!\left(\sigma\left(n+\sum_{q\in Q}|G[q]|\right)\right)
 =O(\sigma n),
\]
including calls that return immediately.
The inverse list $a^{-1}(\{q\})$ is scanned only on the first
visit to $q$.
The inverse lists together contain $n$ entries per letter, and
each $G[x]$ is scanned at most once per letter for
candidate generation. The direct image test scans each returned
pair once per letter as well. Each of the two insertion rules
contributes at most one candidate entry per pair and letter, giving
$O(\sigma n)$ entries altogether. The initial ready lists add one
entry per singular letter, and each entry is removed at most once.
All candidate-list work takes $O(\sigma n)$ time.

\emph{Final components.}
The final call to $\proc{Components}$ scans the $n$ vertices and
$O(n)$ stored edges of $G$, taking $O(n)$ time and space.
Counting its disjoint sink lists also takes $O(n)$ time.

\emph{Total time.}
If the preliminary test fails, preprocessing is all the work.
Otherwise Lemma~\ref{lem:maintenance-cost} bounds component
maintenance by $O(\sigma n)$. Together with the earlier bounds,
this proves $O(\sigma n)$ total time.

\emph{Working space.}
The initialized arrays use $O(\sigma n)$ words. Every additional
list record is created by a counted operation, so there are
$O(\sigma n)$ such records. The recursion stack uses $O(n)$ words:
$\proc{Representative}$ follows a simple parent path, and
$\proc{Visit}$ and $\proc{Outgoing}$ mark vertices before recursing,
with constant-size frames. Working space is $O(\sigma n)$.

On every input passing the preliminary test, each permutation
letter contributes $n$ transition slots and each singular letter
contributes $n$ inverse-list headers. These initialized arrays 
occupy $\Omega(\sigma n)$ words. Such inputs exist for all $n,\sigma\ge2$: take a full-cycle
letter and a letter of rank $n-1$, duplicating letters as needed.
This uses $\Theta(\sigma n)$ working space in the worst case.

\emph{Output.}
The returned lists give distinct complements of maximal witnesses,
with no repeated state within a list. Corollary~\ref{cor:witness-disjoint}
bounds the total entries by $n$.
\end{proof}

\section{Optimality}\label{sec:optimality}
\begin{theorem}\label{thm:lower}
For $n,\sigma\ge2$, every deterministic recognition algorithm requires
$\Omega(\sigma n)$ transition-table queries in the worst case.
\end{theorem}
\begin{proof}
We use the adversarial family of Ferens and
Szyku\l a~\cite[Proposition~3.12]{FS}, introduced for witness
verification.
Let $Q=\mathbb Z/n\mathbb Z$, and let every letter act as $b(q)=q+1$. Only $Q$ is reachable, so this automaton is not completely reachable.

Suppose an entry $a(q)$ is not queried. Change only that entry from
$q+1$ to $q$. Because $\sigma\ge2$, another letter still acts as $b$.
The modified letter satisfies
\[
 E_a=\{q+1\},\qquad |a^{-1}(\{q\})|=2.
\]
In the edgeless graph, the initial candidate $(q+1,q,a)$ is eligible,
so Lemma~\ref{lem:safety} shows that $q+1\to q$ is safe. Applying powers
of $b$ to this edge gives a directed cycle through $Q$ consisting
of safe edges. Strong
connectivity and~\eqref{eq:safe-path} force $\W=\varnothing$,
so the modified automaton is completely reachable.

The two inputs agree at every queried entry but have different answers. A correct algorithm must query all $\sigma n$ entries on the first input. This gives the claimed lower bound.
\end{proof}

\section*{Statement of AI use}
Much of this paper was written by OpenAI's GPT 6.2 Astra in an extended dialogue with the author. 
The author added introductory material and references,
revised proofs for clarity,
and takes full responsibility for the correctness of the paper.
A Lean formalization is available at
{\urlstyle{same}\url{https://github.com/jn1z/CompletelyReachable}}.

\end{document}